\documentclass[aps,preprint,amsmath,amssymb]{revtex4-1}
\usepackage{slashed}
\usepackage{graphicx}
\usepackage{color}
\newcommand{\nn}{\nonumber}
\newcommand{\bd}{\begin{document}}
\newcommand{\ed}{\end{document}}
\newcommand{\bc}{\begin{center}}
\newcommand{\ec}{\end{center}}
\newcommand{\be}{\begin{eqnarray}}
\newcommand{\ee}{\end{eqnarray}}
\newcommand{\ba}{\begin{array}}
\newcommand{\ea}{\ed{array}}
\newcommand{\strich}[1]{#1  \! \! \slash}
\newcommand{\eqn}{\global\def\theequation}
\newcommand{\sw}{sin^2 \theta_W}
\newcommand{\fbd}{f_B}
\renewcommand{\thefootnote}{\alph{footnote}}
\newcommand{\se}{\section}
\newcommand{\sse}{\subsection}
\newcommand{\bi}{\bibitem}
\def\figcap{\section*{Figure Captions\markboth
     {FIGURECAPTIONS}{FIGURECAPTIONS}}\list
     {Figure \arabic{enumi}:\hfill}{\settowidth\labelwidth{Figure 999:}
     \leftmargin\labelwidth
     \advance\leftmargin\labelsep\usecounter{enumi}}}
\let\endfigcap\endlist \relax
\def\reflist{\section*{References\markboth
     {REFLIST}{REFLIST}}\list
     {[\arabic{enumi}]\hfill}{\settowidth\labelwidth{[999]}
     \leftmargin\labelwidth
     \advance\leftmargin\labelsep\usecounter{enumi}}}
\let\endreflist\endlist \relax

\def\Journal#1#2#3#4{{#1} {{\bf #2},} {#4} {(#3)}}
\def\NCA{Nuovo Cimento}
\def\NIM{Nucl. Instrum. Methods}
\def\NIMA{{Nucl. Instrum. Methods} A}
\def\NP{{Nucl. Phys.} }
\def\NPB{{Nucl. Phys.} B }
\def\NPA{{Nucl. Phys. A}}
\def\PLB{{Phys. Lett.}  B}
\def\PL{{Phys. Lett.}}
\def\PPSA{{Proc. Phys. Soc.} A}
\def\PRP{{ Phys. Rep.}}
\def\PRL{ Phys. Rev. Lett.}
\def\PR{{Phys. Rev.}}
\def\PRD{{Phys. Rev.} D}
\def\PRC{{Phys. Rev.} C}
\def\ZP{{Z. Phys.}}
\def\ZPC{{Z. Phys. C}}
\def\EPJ{{Eur. Phys. J.}}
\def\EPJC{{Eur. Phys. J.} C}
\def\ZPA{{Z. Phys.} A}
\def\MPL{{Mod. Phys. Lett.}}
\def\MPLA{{Mod. Phys. Lett.} A}
\def\CPC{Comput. Phys. Commun.}
\def\JHEP{{J. High Energy Phys.}}
\def\JPG{{J. Phys. G.}}
\def\SJNP{Sov. J. Nucl. Phys.}
\def\NCA{ Nuovo Cimento}
\def\NIM{ Nucl. Instrum. Methods}
\def\NIMA{{ Nucl. Instrum. Methods} A}
\def\NP{{ Nucl. Phys.}}
\def\ANP{{Adv. Nucl. Phys.}}
\def\CPC{{Comput. Phys. Commun.}}

\begin{document}
\title{Electromagnetic $\Sigma^0\to\Lambda$ Transition Form Factors
in Light-Front Quark Model}

\author{Chong-Chung Lih$^1$\footnote{cclih123@gmail.com}, Cong-Yu Li$^{1,2,3}$\footnote{licongyu24@mails.ucas.ac.cn}
and Chao-Qiang Geng$^{1,4}$\footnote{cqgeng@ucas.ac.cn}}
\affiliation{
$^1$School of Fundamental Physics and Mathematical Sciences,
Hangzhou Institute for Advanced Study, UCAS, Hangzhou 310024, China\\
$^{2}$Institute of Theoretical Physics,~UCAS, Beijing 100190, China\\
$^{3}$University of Chinese Academy of Sciences, 100190 Beijing, China\\
$^4$Synergetic Innovation Center for Quantum Effects and Applications, Hunan Normal University, Changsha 410081, China}

\date{\today}

\begin{abstract}

We study the electromagnetic form factors of the
$\Sigma^0\to\Lambda$ transition in the light-front quark model.
The recent observation of the Dalitz decay
$\Sigma^0\to\Lambda e^+e^-$ by the BESIII Collaboration provides a
new experimental opportunity to investigate the electromagnetic
structure of this neutral hyperon transition. We calculate the
Dirac- and Pauli-type transition form factors and the corresponding
electric and magnetic ones, with particular emphasis on the
photon-point normalization and the momentum-transfer dependence.
Our calculations show an absolute branching ratio of 
$B(\Sigma^{0} \to \Lambda\,e^{+} e^{-}) $
=$(6.04^{+1.07}_{-1.00} \pm 0.57)\times 10^{-3}$, 
with a magnetic moment ratio of $1.71\pm 0.16$. We also compare our 
 results with the transition branch ratios and magnetic moments 
measured in the BESIII experiments, as well as with existing theoretical expectations.

\end{abstract}

\maketitle

\se{Introduction}

Understanding the internal structure of hadrons remains one of the
central challenges of nonperturbative quantum chromodynamics (QCD).
Electromagnetic form factors provide particularly useful probes of
hadron structures because they connect measurable electromagnetic
processes with the underlying distributions of quarks and their
relativistic motions inside a bound state. For unstable hyperons,
it is difficult to have direct electromagnetic scattering experiments.
Electromagnetic transitions between hyperons therefore result in an
important alternative source of information on their internal
structure. Among the ground-state octet baryons, the
$\Sigma^0\to\Lambda$ transition is especially interesting because it
is the only electromagnetic transition between two distinct
spin-$1/2$ members of the octet that is allowed as a radiative
transition.

Recently, the BESIII Collaboration has reported the first measurement of the absolute 
branching fraction for the Dalitz decay of the hyperon, given by
$B(\Sigma^{0}\to\Lambda\,e^{+}e^{-})=(6.34\pm0.25\pm0.23)\times10^{-3}$~\cite{BESIII}. 
This deviates from the PDG value of $(5.5\times10^{-3})$ by approximately 2$\sigma$~\cite{PDG}. 
The measured magnetic moment $\mu/\mu_{N}$ for this decay is 
$(1.74\pm0.03\pm0.09)$, 
which also deviates from the PDG average  within the 2$\sigma$ range. 
This experiment provides the most precise measurements to date of 
the decay fraction and the decay magnetic moment, offering valuable 
insights into the intrinsic structure of the $\Sigma^{0}$ hyperon and its decay mechanism. 
The electromagnetic $\Sigma^0\to \Lambda$ transition has been studied
for many years in phenomenological, dispersive, chiral, lattice, and
quark-model approaches.~\cite{Feinberg,Abers,ChiralPT,Granados,Husek} 
In particular, in Ref.~\cite{Granados}, the low-energy conversion factors 
were examined within the dispersion framework, 
and the electric and magnetic transition form factors in the 
low-energy region were predicted. 
In Ref.~\cite{Husek}, 
the $\Sigma^0\to\Lambda e^+e^-$ process and its radiative 
corrections were discussed in detail. 
Because the available phase space is small, approximately 77 MeV, 
the decay is strongly dominated by the magnetic transition contribution, 
whereas the momentum-transfer dependence of the transition form factors 
produces smaller corrections~\cite{Husek}.    

In this study, 
we use light-front (LF) quark-diquark wave functions~\cite{lf1,lf2, BS1,BS2,BS3,lf3} 
to calculate the transition form factors and the Dalitz decay rate of 
$\Sigma\to\Lambda\,e^{+}e^{-}$ within the framework of the Standard Model (SM). 
From a phenomenological perspective, 
the LF formalism incorporated the 
diquark model~\cite{diquark1,diquark3,diquark4,diquark2} 
provides a simple, non-perturbative, 
and relativistic framework for calculating hadron form factors, 
in which the longitudinal momentum fractions and transverse momenta 
of the constituent quarks are treated explicitly. 
LF approaches have also been successfully applied to 
electromagnetic form factors of baryons and timelike baryon productions. 
In particular, a recent LF quark model (LFQM) study of $e^+e^-\to B\bar B$, 
with $B=\Lambda,\Sigma,\Xi$, demonstrated that the framework can 
give a simultaneous description of several timelike baryon 
electromagnetic form factors and their comparison with the BESIII data~\cite{LihGeng}. 
This provides a useful motivation for applying the same relativistic 
LF framework to the off-diagonal $\Sigma^0\to\Lambda$ transition. 
From a physical perspective, the lepton pair carries timelike four-momentum, 
so we evaluate the form factors directly in the physical region 
$4 m^{2}_{e} \leqq q^2 \leqq (M_{\Sigma}-M_{\Lambda})^2$.

This paper is organized as follows. 
Sec. II describes the decay kinematics, defines the electromagnetic 
transition current, and
derives the active-quark and active-diquark contributions to the form factors. 
Our numerical results and discussions are given in  Sec. III. 
We conclude in Sec. IV.

\section{A framework for $\Sigma^{0}\to \Lambda$}

\sse{Kinematics and amplitude of $\Sigma^{0}\to \Lambda$}

The most general electromagnetic current for 
$\Sigma^{0}\to \Lambda$ is~\cite{Abers,ChiralPT}
\be
T^\mu=\bar u(P')\left[f_1\gamma^\mu+\frac{i f_2}{M_\Sigma+M_\Lambda}q_\nu\sigma^{\mu\nu}
+f_3q^\mu\right]u(P).
\label{hc}
\ee
The Dalitz amplitude of $\Sigma^{0}\to \Lambda e^{+}\,e^{-}$ is proportional to
\be
{\cal M}=\frac{e^2}{q^2}\,L_{\mu}\,T^\mu\,,
\ee
where $L_{\mu}$ is leptonic current, as
\be
L^\mu=\bar v(p_+)\gamma^\mu v(p_-)\,.
\label{lc}
\ee
Here, we use $q=P-P'=p_{+}+p_{-}$. In the $\Sigma^0$ rest frame, the
differential width $d^2\Gamma/dq$ is
\be
\frac{d\Gamma}{dq}&=&\frac{\alpha^2\,p_\Lambda}{\pi q^3 M_\Sigma^2}
((M_\Sigma-M_\Lambda)^2-q^2)\sqrt{1-\frac{4m^2}{q^2}}(q^2+2m^2)\nonumber \\
&&\times\left[\frac{f_1^2((M_\Sigma+M_\Lambda)^2+2q^2)}{3q^2}-2f_1f_2
+\frac{f_2^2(2(M_\Sigma+M_\Lambda)^2+q^2)}{3(M_\Sigma+M_\Lambda)^2}\right]\,,
\label{dbr}
\ee
where
\be
p_\Lambda\equiv|\mathbf p|
=\frac{\sqrt{((M_\Sigma-M_\Lambda)^2-q^2)((M_\Sigma+M_\Lambda)^2-q^2)}}{2M_\Sigma}\,,
\ee
and $f_3$ vanishes in the calculation because $q_\mu L^{\mu\nu}=0$. 
In the process of $\Sigma^0\to\Lambda\,e^{+}\,e^{-}$, 
$\Sigma^0$ and $\Lambda$ both appear only in the diagonal elements 
of the standard baryon octet matrix. 
As a result, in the SU(3) EM current argument, 
$f_1$ is an F-type vector (Dirac) transition form factor 
that is not included in the $\bar\Lambda\Sigma^0$ term. 
This makes $f_1=0$ over the entire $q^2$ interval 
but this selection rule does not require the magnetic form factor $f_2$ to vanish. 
Another argument is to use the current conservation along with the 
regularization to get $f_1(0)=0$ or close to 0. 
However, when there is $\text{SU}(3)$-flavor symmetry breaking, with $m_u=m_d\not=m_s$, 
a small residual term may remain in $f_1(0)$. 
In this case, the $q^2$ term in the denominator of the 
$f_1$ term in Eq.~(\ref{dbr}) may increase the decay width.

We also expect a weak neutral current contribution. Consequently, 
using an approach similar to Eq.~(\ref{lc}), there is a weak lepton current 
as follows:
\be
L^{\mu}_{WN}=\bar u(p_+)\gamma^{\mu}(g_{v}+g_{A}\gamma_{5}) v(p_-),
\label{wnlc}
\ee
For the weak hadron current, the matrix elements are defined 
similarly to Eq. (2). Under the SU(3) approximation or the conserved 
vector current (CVC) approximation for weak neutral currents, 
this term can be written as
\be
W^\mu=\bar u(P')\left[f_{W}\gamma^\mu\gamma_{5} 
+\frac{i f_{2W}}{M_\Sigma+M_\Lambda}q_\nu\sigma^{\mu\nu}\right]u(P).
\label{wnhc}
\ee
Compareing Eq.~(\ref{hc}) with Eq.~(\ref{wnhc}), where $f_{2}\simeq f_{2W}$, 
the decay amplitude can be rewritten as
\be
{\cal M}=\frac{e^2}{q^2}\,L_{\mu}\,T^\mu+\frac{G}{\sqrt{2}}\,L_{WN \mu}\,W^{\mu}.
\label{ampall}
\ee
The total differential width $d^2\Gamma/(dx\,dy)$ becomes as
\be
\frac{d^2\Gamma}{dq\,dy}=\frac{d^2\Gamma_{EM}}{dq\,dy}
+\frac{d^2\Gamma_{WN}}{dq\,dy}+\frac{d^2\Gamma_{INT}}{dq\,dy}\,,
\label{wndeq}
\ee
In Eq.~(\ref{wndeq}), $\frac{d^2\Gamma_{EM}}{dq\,dy}$ is given by Eq.~(\ref{dbr}), 
 $\frac{d^2\Gamma_{WN}}{dq\,dy}$ is very small due to $G_{F}^{2}$, 
and $\frac{d^2\Gamma_{INT}}{dq\,dy}$ makes a relatively large contribution. We have that
\be
\frac{d^2\Gamma_{\rm INT}}{dx}&=&
\frac{\sqrt{2}\alpha f_{2 w} g_V G_{F}\,p_\Lambda}{2\pi^{2}M^{2}_{\Sigma}\,q} 
\left(2 m_e^2+x^2\right)\sqrt{1-\frac{4 m_e^2}{x^2}} 
  \left[(m_{\Sigma }-m_{\Lambda })^2-x^2\right] \nonumber \\
&&\Bigg\{\frac{f_2 \left(2
   \left(m_{\Lambda }+m_{\Sigma }\right)^2+x^2\right)}{3
   \left(m_{\Lambda }+m_{\Sigma }\right)^2} -f_1\Bigg\}\,.
\ee

\sse{The form factor of an active single quark sector}

The baryonic transition form factor is a fundamental property of hyperons, 
used to describe the dynamic behavior of transitions between two states. 
With regard to the decay amplitude $\Sigma^{0}\to \Lambda$, according 
to the description in the previous subsection, 
the transition matrix element can be expressed as 
$\langle B_{f} |\mathcal{\bar{Q}}\gamma^{\mu}\mathcal{Q}^{\prime}|B_{i}\rangle$, 
which is parameterized by four form factors 
$f_{i}(q^{2})$ ($i = 1, 2$), given by
\be
&&\langle B_{f}(P^{\prime},S^{\prime},S_z^{\prime})
|\mathcal{\bar{Q}}\gamma^{\mu}\mathcal{Q}^{\prime}
|B_{i}(P,S,S_z)\rangle \nonumber\\
&& =  \bar{u}(P^{\prime},S_{z}^{\prime})
\Big[\gamma^{\mu} f_{1}(q^{2})
+i \frac{f_{2}(q^{2})}{M_{B_{i}}+M_{B_{f}}}\sigma^{\mu\nu}q_{\nu} \Big]
u(P,S_{z})\,,
\label{transitionVA}
\ee
where $q=P-P^{\prime}$, $P^{(\prime)}$ and $S_{z}^{(\prime)}$ 
represent the momentum and spin of $\Lambda$, respectively. 
It follows that these form factors encode the nonperturbative 
strong-interaction dynamics of the baryonic transition.

In order to calculate the form factors in the LFQM,
we treat the baryon as a bound state described 
in the quark-diquark picture of $q_1$ and $q_{2,3}$,
where $q_{2,3}$ are combined into a single diquark, expressed as $q_{[2,3]}$.
Explicitly, the baryon bound state with the total momentum
$P$ and spin $S$ can be written as~\cite{diquark2,LihGeng,WF2}
\be
|B (P,S,S_{z})\rangle & = & \int\{d^{3}p_{1}\}
\{d^{3}p_{2}\}2(2\pi)^{3}\delta^{3}(P-p_{1}-p_{2})\nonumber \\
&  & \times\sum_{\lambda_{1},\lambda_{2}}\Psi^{SS_{z}}
(p_{1},p_{2},\lambda_{1},\lambda_{2})|q_{1}(p_{1},\lambda_{1})[q_2, q_3]
(p_{2},\lambda_{2})\rangle\,,
\label{boundstate}
\ee
where $q_{1}=u,~d$ and $s$ denotes the active quark, 
$[q_2, q_3]$ represents the diquark, and
$\Psi^{SS_{z}}$ stands for the total wave function and 
$p_{1,2}$  are the on-shell LF momenta, which satisfy
\be
        && p^+_1=x_1 P^+, \quad p^+_2=x_2 P^+, \quad x_1+x_2=1\,,\nn \\
        && p_{1\bot}=x_1 P_\bot+k_\bot, \quad p_{2\bot}=x_2
        P_\bot-k_\bot\,,
\label{Pfraction}
\ee
with $(x_{1,2},k_\perp)$ being the longitudinal momentum fractions
and transverse momenta of the constituent particles.
Using the Melosh transformation~\cite{Melosh:1974cu},
we write the wave function in the following convenient form: 
\be
\Psi^{SS_{z}}(p_{1},p_{2},\lambda_{1},\lambda_{2})=
\frac{1}{\sqrt{2(p_{1}\cdot P+m_{1}M_{0})}}\bar{u}(p_{1},\lambda_{1})
\Gamma_{l,m} u(P,S_{z})\phi(x,k_{\perp})\,,
\label{1/2}
\ee
where $\Gamma_{l,m}$ is the coupling vertex function of the decaying quark $q_{1}$
and the diquark in the baryon state, given by:
\be
&&\Gamma_{l,m}=C_{S}~~~~~~~~~~~~~~~~~~~~~~(\rm{for~the~scalar~diquark})\,, \nonumber \\
&&\Gamma_{l,m}=C_{A}\gamma_{5}\strich\epsilon(p_{2},\lambda_{2})
~~~~~(\rm{for~the~axial~vector~diquark})\,.
\ee
For the scalar diquark, the coupling vertex is $\Gamma_{l,m}=1$.
Regarding the distribution amplitude function of $\phi(x,k_{\perp})$ in Eq.~(\ref{1/2}), 
we use the following Gaussian-type function:

\be
\phi(x,k_{\perp})=4\left(\frac{\pi}{\beta^{2}}\right)^{3/4}\sqrt{\frac{dk_{z}}{dx}}\exp
\left(\frac{-\vec{k}^{2}}{2\beta^{2}}\right)\,,
\label{DA}
\ee
where $\beta$ is the baryon shape parameter and $k_z$ is defined by
\be
k_z=\frac{xM_0}{2}-\frac{m^2_{2}+k^2_{\perp}}{2xM_0}\,,~~~~~
M_0^2&=&{ m_{1}^2+k_\bot^2\over 1-x}+{ m_{2}^2+k_\bot^2\over  x}\,.
\ee
\begin{figure}[h]
\includegraphics{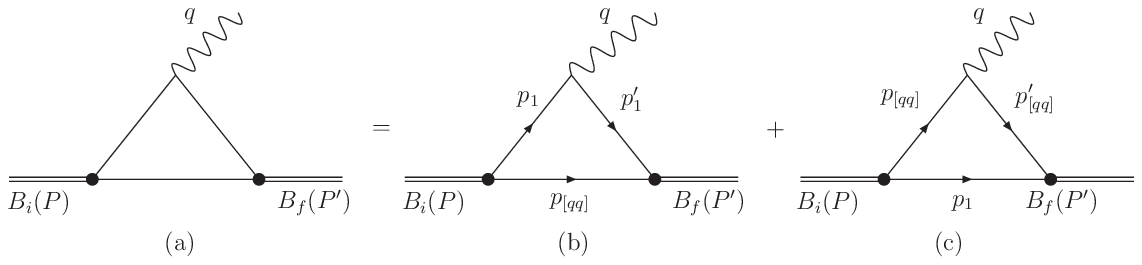}
\vskip 4cm
\caption{The effective treatment of the LF amplitude (a) can be decomposed into
active single-quark sector (b) and the active diquark sector (c).}
\label{fig1}
\end{figure}
Using the bound states of
$|B_{i}(P,S,S_z)\rangle$ and $|B_{f}(P^{\prime},S^{\prime},S_z^{\prime})\rangle$
in Eq.~(\ref{boundstate}) and the above identities,
we derive the matrix elements of the baryonic transition
in the LF frame. 
As shown in Fig.~\ref{fig1}, the full matrix element 
can be decomposed into contributions from the active single quark 
and active diquark sectors. For the active single-quark sector, in the $\mu=+$ 
component~\cite{LFcal1,LFcal2,LFcal3,LFcal4},
the transition matrix elements are given by
\be
&&\langle B_{f}(P^{\prime},S^{\prime},S_z^{\prime})|
\mathcal{\bar{Q}}\gamma^{+} \mathcal{\bar{Q'}}|B_{i}(P,S,S_z)\rangle\nonumber \\
&=&
C^{(D)}_{q_1}(\theta_{\Sigma\Lambda})\int{\{d^{4}p_{2}\}}
\frac{\chi_{B_{i}}(x,{\bf k}_{\perp}) I^{+}
\chi^{\prime}_{B_{f}}(x',{\bf k'}_{\perp})}{(p_{1}^{2}-m_{1}^{2}+i\epsilon)
(p_{1}^{'2}-m_{1}^{'2}+i\epsilon)}\,,
\label{matrix}
\ee
where $I^{+}=\sum_{\lambda_{2}}\bar{u}(P',S'_{z})
\left[\bar{\Gamma}^{\prime}_{l,m}(\strich p_{1}^{\prime}+m_{1}^{\prime})
\gamma^{+}(\strich p_{1}+m_{1})\Gamma_{l,m}\right]u(P,S_{z})$,
$\bar \Gamma=\gamma^0 \Gamma^\dagger\gamma^0$,
$\chi_{B_{i}}$($\chi^{\prime}_{B_{f}}$) corresponds to the vertex function of the
baryon $B_{i(f)}$, and the flavor spin factor $C^{(D)}_{q_1}(\theta_{\Sigma\Lambda})$ 
is a process dependent overlap factor for the particle transition
with the subscript $q_1$ and superscript $D$ representing
 the active single quark and active diquark, respectively.
For the process $\Sigma^{0} \to \Lambda e^{+}e^{-}$, 
after comparing Eqs.~(\ref{hc}) and (\ref{wnhc}), 
we need only 
$f_{1}$ and $f_{2}$, so we can derive the following relationship:
\be
\langle B_{f}(P^{\prime},S^{\prime},S_z^{\prime})|
V^{+}|B_{i}(P,S,S_z)\rangle
=-2\sqrt{P^{+}P^{\prime}}\bigg\{f_{1}(q^{2})\delta_{S^{\prime}_{z},S_{z}}
+\frac{f_{2} (q^{2})}{M_{B_{i}}+M_{B_{f}}}(\sigma \cdot q_{\perp})\sigma^{3}\,
\delta_{S^{\prime}_{z},-S_{z}}\bigg\}\,,~
\label{LFff}
\ee
with $(\sigma \cdot q_{\perp})\sigma^{3}\,\delta_{S^{\prime}_{z},-S_{z}}$ and  
$\sigma^{3}\delta_{S^{\prime}_{z},S_{z}}$ 
from the trace operation of 
the spinor vertex matrices. Various form factors can be projected through 
the orthogonality of the corresponding $\delta_{S^{\prime}_{z}S_{z}}$ matrices.
Since the system is analyzed in the time-like domain, 
i.e., $q^2 = q^{+}q^{-} - q^2_{\perp} \geq 0$, the momentum is only
transmitted longitudinally, i.e., $q_{\perp} = 0$. 
Therefore, when calculating the matrix elements on the left-hand side of 
Eq.~($\ref{LFff}$), we initially take $q_{\perp} \not= 0$  
and set it to zero only after extracting the form factors. 
On the right-hand side of Eq.~(\ref{LFff}), we have 
$P(P^{\prime})_{\perp}=0$. 
Combined this result with Eq.~(\ref{matrix}), 
we define the rescaled LF spinor projectors 
$\widetilde{\mathcal{P}}^{(1)} \equiv \mathcal{P}(\uparrow, \uparrow)$ 
and $\widetilde{\mathcal{P}}^{(2)} \equiv \mathcal{P}(\downarrow, \uparrow)$:
\be
\widetilde{\mathcal{P}}^{(1)} &=& \frac{1}{8P^{+}P^{\prime +}} (\slashed{P} 
+ M_{0}) \gamma^+ (\slashed{P}' + M'_{0}), \nonumber \\
\widetilde{\mathcal{P}}^{(2)} &=& \frac{1}{8P^{+}P^{\prime +} q^{\nu}_{\bot}} (\slashed{P} 
+ M_{0}) \sigma^{\nu +} (\slashed{P}' + M'_{0}),
\ee
The form factors can be express as follows:
\be
f_{1}(q^{2})
&=& C^{(D)}_{q_1}(\theta_{\Sigma\Lambda})\int{\{d^{4}p_{2}\}}
\frac{\chi_{B_{i}}(x,{\bf k}_{\perp})
\chi^{\prime}_{B_{f}}(x',{\bf k'}_{\perp})}{(p_{1}^{2}-m_{1}^{2}+i\epsilon)
(p_{1}^{'2}-m_{1}^{'2}+i\epsilon)}\,\nonumber \\
&&\times {\rm Tr} [ \widetilde{\mathcal{P}}^{(1)}\,
\bar{\Gamma}^{\prime}_{l,m} (\slashed p_{1}^{\prime}+m_{1}^{\prime})\gamma^{+}
(\slashed p_{1}+m_{1})\Gamma_{l,m}]\,, \nonumber \\
\frac{f_{2}(q^{2})}{M_{B_{i}}+M_{B_{f}}}
&=& C^{(D)}_{q_1}(\theta_{\Sigma\Lambda})\int{\{d^{4}p_{2}\}}
\frac{\chi_{B_{i}}(x,{\bf k}_{\perp})
\chi^{\prime}_{B_{f}}(x',{\bf k'}_{\perp})}{(p_{1}^{2}-m_{1}^{2}+i\epsilon)
(p_{1}^{'2}-m_{1}^{'2}+i\epsilon)}\,\nonumber \\
&&\times{\rm Tr} [ \widetilde{\mathcal{P}}^{(2)}
\bar{\Gamma}^{\prime}_{l,m}(\slashed p_{1}^{\prime}+m_{1}^{\prime})\gamma^{+}
(\slashed p_{1}+m_{1})\Gamma_{l,m}]\,\,.
\label{f2g2}
\ee
where $\nu = 1, 2$ and $(x',{\bf k'}_\perp)$ are the LF relative momentum variables of
${\cal B}_{f}(P^{\prime},S^{\prime},S_z^{\prime})$
with the definitions given by replacing $x\to x'$ and ${\bf k}_\perp \to {\bf k'}_\perp$ 
in Eq.~(\ref{Pfraction}).

Within the valence region, one has that $0 < x < \alpha$, $0 < p_{[qq]}^{+} < P'^{+}$
and $p^{-}_{[qq]} = p^{-}_{[qq]on}$, where the subscript ``$on$"
indicates the on-shell condition, as shown in Fig.~1(b).
Define the scalar mass-momentum combinations 
$A_{i(q_{1})} \equiv (1-x)M_0(k_\perp^2) + m_{1}$ and 
$A_{f(q_{1})} \equiv (1-x)M'_0(k_\perp'^2) + m^{\prime}_{1}$, so that the 
spinor normalization factors can be simplifies to
\be
\mathcal{N}_{i(q_{1})}(k_\perp^2) =  \sqrt{A_{i(q_{1})}^2 + k_\perp^2}, \qquad
\mathcal{N}_{f(q_{1})}(k_\perp'^2) =  \sqrt{A_{f(q_{1})}^2 + k_\perp'^2}\,.
\ee
Evaluating the Dirac traces 
under the LF on-shell prescription, 
as described in Refs.~\cite{LFcal1,LFcal2,LFcal3,LFcal4},
we can derive the transition form factors of the valence region
from Eqs.~(\ref{LFff}) and (\ref{f2g2}) as follows:
\be
f_{1S}(q^{2})&=&\frac{C^{(D)}_{q_1}(\theta_{\Sigma\Lambda})}{16\pi^3}
\int^{r}_{0}dx\int d^{2}{\bf k}_{\perp}
\Phi_{B_{i}}(x,{\bf k}_{\perp}) \Phi_{B_{f}}(x',{\bf k'}_{\perp})
\nonumber \\
&&\times[k_{\perp}\cdot k_{\perp}^{\prime}+ A^{S}_i A^{S}_f]\,,\nonumber \\
\frac{f_{2S}(q^{2})}{M_{B_{i}}+M_{B_{f}}}&=& 
\frac{C^{(D)}_{q_1}(\theta_{\Sigma\Lambda})}{16\pi^3 q_{\perp}^{2}}
\int^{r}_{0}dx\int d^{2}{\bf k}_{\perp}
\Phi_{B_{i}}(x,{\bf k}_{\perp})
\Phi_{B_{f}}(x',{\bf k'}_{\perp})\nonumber \\
&&\times[-A^{S}_{i} (k_{\perp}^{\prime}\cdot q_{\perp})
+A^{S}_{f} (k_{\perp}\cdot q_{\perp})]\,,
\label{f2g2val}
\ee
for those containing scalar diquarks, and 
\be
f_{1A}(q^{2})&=&\frac{C^{(D)}_{q_1}(\theta_{\Sigma\Lambda})}{16\pi^3}
\int^{r}_{0}dx\int d^{2}{\bf k}_{\perp}
\Phi_{B_{i}}(x,{\bf k}_{\perp}) \Phi_{B_{f}}(x',{\bf k'}_{\perp})\,
(\frac{p_{2 \alpha}p_{2 \beta}}{m^{2}_{2}}-g_{\alpha\beta})\nonumber \\
&&\times {\rm Tr} [ \widetilde{\mathcal{P}}^{(1)}
\gamma_{5}\gamma^{\alpha}
(\slashed p_{1}^{\prime}+m_{1}^{\prime})\gamma^{+}
(\slashed p_{1}+m_{1})\gamma_{5}\gamma^{\beta} ]\,, \nonumber \\
\frac{f_{2A}(q^{2})}{M_{B_{i}}+M_{B_{f}}}&=& 
\frac{C^{(D)}_{q_1}(\theta_{\Sigma\Lambda})}{16\pi^3 }
\int^{r}_{0}dx\int d^{2}{\bf k}_{\perp}
\Phi_{B_{i}}(x,{\bf k}_{\perp})
\Phi_{B_{f}}(x',{\bf k'}_{\perp})\,
(\frac{p_{2 \alpha}p_{2 \beta}}{m^{2}_{2}}-g_{\alpha\beta})\nonumber \\
&&\times{\rm Tr} [ \widetilde{\mathcal{P}}^{(2)}
\gamma_{5}\gamma^{\alpha}
(\slashed p_{1}^{\prime}+m_{1}^{\prime})\gamma^{+}
(\slashed p_{1}+m_{1})\gamma_{5}\gamma^{\beta} ]\,,
\label{axial_f2}
\ee
for those containing axial vector diquarks, and 
the subscripts $S$ and $A$ indicate that the spectator quarks are scalar and axial diquarks. 
The factor $r=P^{\prime+}/P^{+}=x/x^{\prime+}$ and $\Phi_{B}$ can be express as:
\be
\Phi_{B}(x,{\bf k}_{\perp})=C_{(S,A)}\frac{\phi(x,k_{\perp})}
{\mathcal{N}_{(i,f)(q_{1})} (k_\perp^2)}\,,
\ee
where 
\be
C_{S}&=&1~~~~~~~~~~~~~~~~~~~~~~~~~~~~~~~~~~~~~~~~~~~~~~~~~~~~~~~~~~~~~~~~~~~~~
\rm{for~the~scalar~diquark}\,, \nonumber \\
C_{A}&=&\sqrt{\frac{2(1-x)\,m_{2}^2\,(p_{1}\cdot P + m_{1}M_{0})}
{(M_{0}^2 - m_{1}^2)^2 + m_{2}^2(M_{0}^2 + 4m_{1}M_{0} - m_{1}^2) - 2m_{2}^4}}~
\rm{for~the~axial~vector~diquark}.
\ee
In $\Sigma^0\to\Lambda\,e^{+}\,e^{-}$ process, 
$\alpha \sim 1$, which causes the form factor of 
the nonvalence state to approach 0.

\sse{The form factor of an active diquark sector}

At the hadronic level, the Lorentz-covariant parameterization of the 
spin-$1/2 \to \text{spin-}1/2$ transition matrix element remains invariant 
regardless of whether the underlying microscopic mechanism is governed by 
an active single quark or an active diquark. 
Since the diquark is a boson (spin-$0$ or spin-$1$), its spinor structure 
only connects the spectator quark $q_1$ to the baryon $B$. 
Therefore, we will now consider within the quark-diquark picture of the 
LFQM, a baryon $B(P,S,S_z)$ with spin $1/2$ as 
consisting of a single spectator quark $q_1$ and an active diquark $q_{[2,3]}$. 

When the diquark acts as the active constituent interacting with the 
external current while the single quark $q_1$ acts as the spectator, 
the covariant spin-momentum wave function derived via the Melosh transformation 
retains the exact same structure as the active-single quark case. 
Because the diquark is a composite bosonlike without a Dirac spinor, 
the quark-level current $J^\mu_{\text{em}}$ couples to the 
active diquark via four effective bosonic electromagnetic vertices below
(see Appendix I):
~\cite{Actdquark1,Actdquark2,Actdquark3,Actdquark4,Actdquark5,Actdquark6}

\begin{enumerate}
\item {Scalar $\to$ Scalar ($S \to S$):}
\be 
S(p'_2)\,J^\mu_{\text{em}}\,S(p_2) 
= e_D f_S(q^2) (p_2 + p'_2)^\mu,
\ee

\item {Axial-Vector $\to$ Axial-Vector ($A \to A$):}
\be
A(p'_2, \lambda'_2)\,J^\mu_{\text{em}}\,A(p_2, \lambda_2) 
= -e_D \, \epsilon^*_\alpha(p'_2, \lambda'_2) \, 
\tilde{\Gamma}^{\mu,\alpha\beta}_{A\to A}(p'_2, p_2) \, \epsilon_\beta(p_2, \lambda_2),
\ee
where the standard spin-1 vertex is
\be
\tilde{\Gamma}^{\mu,\alpha\beta}_{A\to A}(p'_2, p_2) 
= f^{D}_1(q^2) (p_2 + p'_2)^\mu g^{\alpha\beta} + 2 f^{D}_2(q^2) \left( q^\alpha g^{\mu\beta} 
- q^\beta g^{\mu\alpha} \right).
\ee

\item {Axial-Vector $\to$ Scalar ($A \to S$):}
\be
S(p'_2)\,J^\mu_{\text{em}}\,A(p_2, \lambda_2) 
= \Gamma^{\mu,\alpha}_{A \to S}(p'_2, p_2) \, \epsilon_\alpha(p_2, \lambda_2) 
= \kappa_D f_{AS}(q^2) \, \epsilon^{\mu\alpha\rho\sigma} q_\rho p_{2\sigma} \, 
\epsilon_\alpha(p_2, \lambda_2),
\ee

\item {Scalar $\to$ Axial-Vector ($S \to A$):}
\be
A(p'_2, \lambda'_2)\,J^\mu_{\text{em}}\,S(p_2) 
= \epsilon^*_\alpha(p'_2, \lambda'_2) \, \Gamma^{\mu,\alpha}_{S \to A}(p'_2, p_2) 
= \kappa_D f_{AS}(q^2) \, \epsilon^{\mu\alpha\rho\sigma} q_\rho p'_{2\sigma} \, 
\epsilon^*_\alpha(p'_2, \lambda'_2).
\ee
\end{enumerate}
where $e_D = e_{q_2} + e_{q_3}$ is the total diquark charge ($e_{[ud]} 
= +1/3$, $e_{[ds]} = -2/3$, $e_{[us]} = +1/3$). 
The $\kappa_D$ is the magnetic transition coupling proportional to 
the difference of constituent quark magnetic moments inside the diquark:
\be
\kappa_{[ud]} = \frac{e_u}{2m_u} - \frac{e_d}{2m_d}, \qquad
\kappa_{[ds]} = \frac{e_d}{2m_d} - \frac{e_s}{2m_s}, \qquad
\kappa_{[us]} = \frac{e_u}{2m_u} - \frac{e_s}{2m_s}.
\ee
Under $\text{SU}(3)$ breaking ($m_s \neq m_d$), $\kappa_{[ds]} 
= \frac{1}{6}\left(\frac{1}{m_s} - \frac{1}{m_d}\right) \neq 0$. 
To distinguish the intrinsic diquark form factors from the hadronic
form factors $f_{1,2}(q^2)$, we denote them with the superscript $D$.
In the point-like diquark approximation ($\Lambda \to \infty$),
all four intrinsic form factors reduce to unity:
$f_S(q^2) = f_1^D(q^2) = f_2^D(q^2) = f_{AS}(q^2) = 1$. 
We redefined the scalar mass-momentum combinations 
$A_{i(D)} \equiv (1-x)M_0(k_\perp^2) + m_{q_1}$ and 
$A_{f(D)} \equiv (1-x)M'_0(k_\perp'^2) + m_{q_1}$, 
so that the spinor normalization factor simplifies to
\be
\mathcal{N}_{i(D)}(k_\perp^2) = \frac{1}{\sqrt{1-x}} \sqrt{A_{i(D)}^2 + k_\perp^2}, \qquad
\mathcal{N}_{f(D)}(k_\perp'^2) = \frac{1}{\sqrt{1-x}} \sqrt{A_{f(D)}^2 + k_\perp'^2}\,.
\ee
Evaluating the Dirac traces and tensor contractions under the LF 
on-shell prescription ($p_2^- = \frac{m_{D_A}^2 + k_\perp^2}{x P^+}$), 
the trace term 
$I^{+,(q_1)}_{i \to j}(S_z, S'z)$ 
is given by the following for the four types of diquark transitions:

\begin{enumerate}
\item \textbf{$S \to S$ Trace Terms:}
\be
I^{(1),(q_1)}_{S \to S}(k_\perp^2, k_\perp'^2, q^2) 
&=& 2 x\, e_D f_S(q^2)\, {\rm Tr}\left[ (\slashed{p}_1 + m_{q_1})\, 
\widetilde{\mathcal{P}}^{(1)} \right]\,, \nn \\
I^{(2),(q_1)}_{S \to S}(k_\perp^2, k_\perp'^2, q^2) 
&=& 2 x\, e_D f_S(q^2)\, {\rm Tr}\left[ (\slashed{p}_1 + m_{q_1})\, 
\widetilde{\mathcal{P}}^{(2)} \right] \,.
\ee

\item \textbf{$A \to A$ Trace Terms:}
\be
I^{(1),(q_1)}_{A \to A}(k_\perp^2, k_\perp'^2, q^2) 
&=& e_D\, \mathcal{C}_A(x, k_\perp'^2)\mathcal{C}_A(x, k_\perp^2)\, 
{\rm Tr}\left[ \gamma^\rho (\slashed{p}1 - m_{q_1}) \gamma^\nu\,  
\widetilde{\mathcal{P}}^{(1)} \right]  \nn \\
&& \times\Pi_{\rho\alpha}(p'2)\, 
\tilde{\Gamma}^{+,\alpha\beta}_{A\to A}(p'_2, p_2)\, \Pi_{\beta\nu}(p_2) \,, \nn \\
I^{(2),(q_1)}_{A \to A}(k_\perp^2, k_\perp'^2, q^2) 
&=& e_D\, \mathcal{C}_A(x, k_\perp'^2)\mathcal{C}_A(x, k_\perp^2)\, 
{\rm Tr}\left[ \gamma^\rho (\slashed{p}_1 - m_{q_1}) \gamma^\nu\, 
\widetilde{\mathcal{P}}^{(2)} \right]  \nn \\
&& \times\Pi_{\rho\alpha}(p'2)\, 
\tilde{\Gamma}^{+,\alpha\beta}_{A\to A}(p'_2, p_2)\, \Pi_{\beta\nu}(p_2) \,.
\ee

\item \textbf{$A \to S$ Trace Terms:}
\be
I^{(1),(q_1)}_{A \to S}(k_\perp^2, k_\perp'^2, q^2) 
&=& -\kappa_D f_{AS}(q^2)\, \mathcal{C}_A(x, k_\perp^2)\, 
\epsilon^{+\nu\rho\sigma} q_\rho p_{2\sigma}\, 
{\rm Tr}\left[ (\slashed{p}_1 + m_{q_1}) \gamma_5 \gamma_\nu\, 
\widetilde{\mathcal{P}}^{(1)} \right] \,,\nn \\
I^{(2),(q_1)}_{A \to S}(k_\perp^2, k_\perp'^2, q^2) 
&=& -\kappa_D f_{AS}(q^2)\, 
\mathcal{C}_A(x, k_\perp^2)\, \epsilon^{+\nu\rho\sigma} q_\rho p_{2\sigma}\, 
{\rm Tr}\left[ (\slashed{p}_1 + m_{q_1}) \gamma_5 \gamma_\nu\, 
\widetilde{\mathcal{P}}^{(2)} \right] \,.
\ee

\item \textbf{$S \to A$ Trace Terms:}
\be
I^{(1)\,(q_1)}_{S \to A}(k_\perp^2, k_\perp'^2, q^2) 
&=& -\kappa_D f_{AS}(q^2)\,\mathcal{C}_A(x, k_\perp'^2) , 
\epsilon^{+\nu\rho\sigma} q_\rho p_{2\sigma}\,
{\rm Tr}\left[ \gamma_\nu \gamma_5 (\slashed{p}_1 + m_{q_1})\, 
\widetilde{\mathcal{P}}^{(1)} \right] \,,\nn \\
I^{(2),(q_1)}_{S \to A}(k_\perp^2, k_\perp'^2, q^2) 
&=& -\kappa_D f_{AS}(q^2) \, \mathcal{C}_A(x, k_\perp'^2)\, 
\epsilon^{+\nu\rho\sigma} q_\rho p_{2\sigma}\, 
{\rm Tr}\left[ \gamma_\nu \gamma_5 (\slashed{p}_1 + m_{q_1})\, 
\widetilde{\mathcal{P}}^{(2)} \right] \,.
\ee
\end{enumerate}
We note that the superscripts $1$, $2$ and $q_1$ 
correspond to $f_1$, $f_2$ and the spectator single quark,
 respectively. 
Including both active-diquark ($D$) and active-single quark ($q_1$) contributions, 
the total transition form factors are evaluated via
\be
f_1(q^2) &=&\sum_{q_1 \in {s,u,d}} \sum_{i,j \in {S,A}} 
C^{(q_1)}_{i \to j}(\theta_{\Sigma\Lambda})\,
\int \frac{dx\,d^2k_\perp}{2(2\pi)^3 x(1-x)} \nn \\
&&  \frac{\phi'_{(q_1, j)}(x, k_\perp'^2) , 
\phi_{(q_1, i)}(x, k_\perp^2)}{\mathcal{N}^{'(q_1)}_{j(D)}(k_\perp'^2) , 
\mathcal{N}^{(q_1)}_{i(D)}(k_\perp^2)}\, I^{(1), (q_1)}_{i \to j}(q^2) 
+e_{q_1} \sum_{q_1 \in {s,u,d}} \sum_{D \in {S,A}} C^{(D)}_{q_1}(\theta_{\Sigma\Lambda})
\,f^{(1)D}_{q_1}(q^2), \nn \\
f_2(q^2) &=& -(M_{\Sigma^0} + M_\Lambda) 
\sum_{q_1 \in {s,u,d}} \sum_{i,j\in{S,A}}
C^{(q_1)}_{i \to j}(\theta_{\Sigma\Lambda})\,
\int \frac{dx\,d^2k_\perp}{2(2\pi)^3 x(1-x)} \nn \\
&& \frac{\phi'_{(q_1, j)}(x, k_\perp'^2) , 
\phi_{(q_1, i)}(x, k_\perp^2)}{\mathcal{N}^{'(q_1)}_{j(D)}(k_\perp'^2) , 
\mathcal{N}^{(q_1)}_{i(D)}(k_\perp^2)}\, I^{(2), (q_1)}_{i \to j}(q^2) 
+ e_{q_1} \sum_{q_1 \in {s,u,d}} \sum_{D \in {S,A}} C^{(D)}_{q_1}(\theta_{\Sigma\Lambda})\,
\,f^{(2)D}_{q_1}(q^2).
\ee
The active-single quark and active-diquark flavor-spin transformation weights 
$C^{(D)}_{q_1}(\theta_{\Sigma\Lambda})$ and 
$C^{(q_1)}_{i \to j}(\theta_{\Sigma\Lambda})$ are shown in Appendix II, 
with the charge factor already included.

\se{Numerical Results And Discussions}

\sse{Form factors}
To numerically evaluate the exclusive transition form factors in the LFQM,
we work directly in the timelike region.
In the our calculations, we assume $q_{\perp}\neq 0$ 
and only set $q_{\perp}= 0$ in the final numerical calculation. 
In the numerical analysis, the input parameters are 
shown in Table~\ref{parameter},~\cite{diquark2,LFQM1} 
\begin{table}[htbp]
\caption{Input parameters for the $\Sigma^0\to\Lambda$ transition}
\vskip 0.2in
\label{parameter}
\begin{tabular}{ c c  c  c  c  c  c  c  c} \hline
$m_{u,d}$ & $m_{s}$ & $m_{[qq']S}$ & $m_{[qq']A}$ & $m_{[qs]S}$ & $m_{[qs]A}$ & 
$~\beta_{u[qq^{\prime}]S}$ & $~\beta_{s[qq^{\prime}]A}$ & $\theta_{\Sigma\Lambda}$
\\ \hline \hline
$0.24$ & $0.44$ & $0.55\pm0.025$ & $0.73\pm0.03$ & $0.72\pm0.03$ & $0.89\pm0.03$ & 
$0.55\pm0.03$ & $0.25\pm0.025$ & $~1.0$ 
\\ \hline
\end{tabular}
\end{table}
where subscript $A$ and $S$ denote axial and scalar diquarks, respectively.
To describe the momentum $q^2$ behaviors,
we parameterize the form factor using the double-pole forms of
\be
F(q^2)=\frac{F(0)}{1+a(q^2/M_{pole}^{2})+b(q^4/M_{pole}^{4})}\,,
\label{fit1}
\ee
where $M_{pole}=1.1926$ GeV is treated as an effective hadronic scale characterizing 
the momentum dependence of the form factors, and $(F(0),a,b)$ 
can be determined in the numerical analysis. 
The sign convention in Eq. (\ref{fit1}) follows the fitting definition adopted in the present work.
For Eq.~(\ref{fit1}), describing the $q^2$ dependence of the form factors, 
the results of the parameterization are shown in Table~\ref{Table1}. 

\begin{figure}[t!]
\includegraphics[width=3.1in]{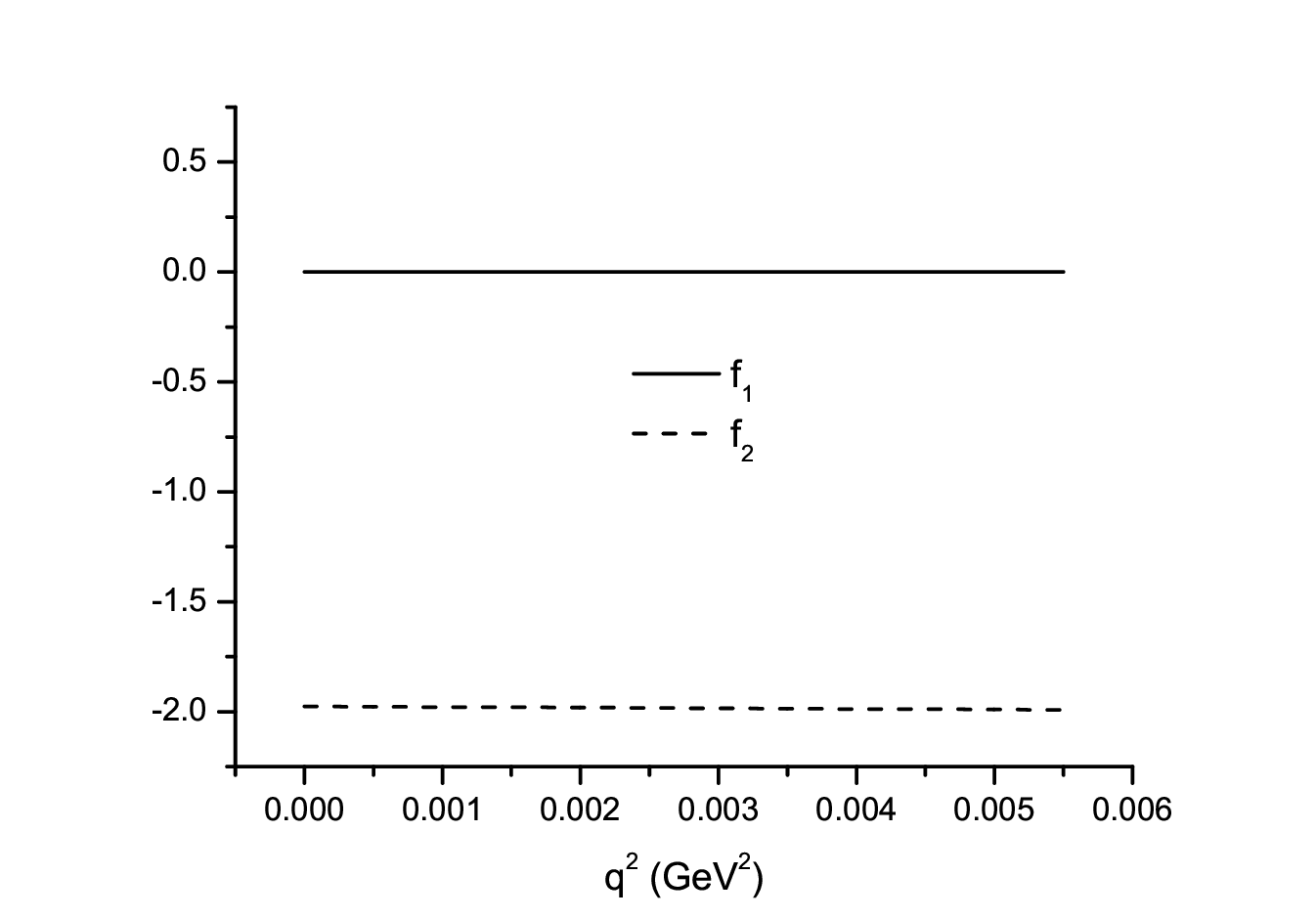}
\caption{Transition form factors for $\Sigma^0\to\Lambda$.}
\label{fig2}
\end{figure}

Table 2 shows the form factors for the active single quark and active diquark, 
as well as the results of the fit using Eq.~(\ref{fit1}). 
Here, only the central values of $a$ and $b$ in $f_{1}$ are used, 
primarily because the error in $f_{1}$ would cause it to cross the zero. 
For $f_{1}$, the results for the single-quark and diquark channels 
are very similar but differ by a negative sign, which implies that 
$f_{1}\sim 0$. This is consistent with the requirement of 
charge neutrality for the Dirac transition form factor $f_1(q^2)$ in 
the exact $\text{SU} (3)$ symmetry limit, $f_1(0) \to 0$; 
only due to the $\text{SU}(3)$ flavor symmetry breaking 
does a minuscule residual value $f_1(0) = +0.0012$ remain. 
As for $f_2(0)$, surprisingly, active two-quarks account for $82.3\%$ of the total value, 
with the isospin-flip channel $[ud]_A \to [ud]_S$ constituting 
the dominant $70\%$ of the total, 
while active single quarks contribute the remaining $17\sim 18\%$. 
\begin{table}[htbp]
\caption{Form factors of the $\Sigma^0\to\Lambda$ transition}
\vskip 0.2in
\label{Table1}
\begin{tabular}{|c||c|c|c|c|c|c|} \hline
$\Sigma^0\to\Lambda$ & $f_{1}$ & $f_{2}$ 
\\ \hline \hline
$F_{{\rm Active~Single~quark}}(0)$ & $0.0320\pm0.003$ & $-0.2728\pm0.025$ 
\\ \hline
$F_{{\rm Active~Diquark}}(0)$ & $-0.0308\pm0.002$ & $-1.7032\pm0.185$ 
\\ \hline\hline
$F_{Total}(0)$ & $0.0012\pm0.0035$ & $-1.976\pm0.186$ 
\\ \hline
$a$ & $-4.419$ & $-2.073\pm0.115$ 
\\ \hline
$b$ & $6.993$ & $1.255\pm0.138$
\\ \hline
\end{tabular}
\end{table}
Fig.~\ref{fig2}, shows $f_1(q^2)$ and $f_2(q^2)$ across the physical decay region 
for the $\Sigma^0\to\Lambda$ transition. 

\sse{Decay rate fractions }

Table \ref{Table3} compares our predictions with experimental measurements 
and previous calculations, 
where (a) and (b) represent our predictions with and without 
$f_{1}$ contributions, respectively. 
\begin{table}[htbp]
\caption{Decay rate fractions for  
$\Sigma^0\to\Lambda e^{+}\,e^{-}$ and $R_{\mu/\mu_{N}}$.}
\vskip 0.2in
\label{Table3}
\begin{tabular}{|c||c|c|c|} \hline
 Result & $\frac{\Gamma(\Sigma^0\to\Lambda e^{+}\,e^{-})}{\Gamma_{{\rm Total}}}\times 10^{-3}$ &
$ \frac{\Gamma(\Sigma^0\to\Lambda e^{+}\,e^{-})}{\Gamma(\Sigma^0\to\Lambda\gamma)}\times 10^{-3} $ & 
$R_{\mu/\mu_{N}}$
\\ \hline \hline
 (a) & $(6.04^{+1.073}_{-1.0}\pm0.57_{\tau_{\Sigma^0}}) $ &
$(6.08^{+0.13}_{-0.1})$ & $1.71^{+0.16}_{-0.16}$
\\ \hline
 (b) ($f_{1}=0$) & $(5.46^{+1.07}_{-1.01}\pm0.52_{\tau_{\Sigma^0}}) $ 
& $(5.49\pm0.02) $ & $1.71^{+0.16}_{-0.16}$
\\ \hline
BESIII~\cite{BESIII} & $6.34\pm0.34$ 
& $6.34\pm0.34$ & $1.74\pm0.09$
\\ \hline
PDG~\cite{PDG} & $-$ & $5$ & $1.61\pm0.08$
\\ \hline
model-independent~\cite{Abers} & $-$ & $5.43$ & -
\\ \hline
QED radiative correction~\cite{Husek} & $5.51(2)$ & $-$ & -
\\ \hline
QED (Kroll-Wada) & $5.45$ & $-$ & $ - $ \\ \hline
ChPT / Dispersion & $5.48\text{--}5.52$ & $5.48\text{--}5.52$ & $1.61\pm0.08$ \\ \hline
Lattice QCD & - & - & $-1.55 \pm 0.10$ \\ \hline
Covariant Quark / Bag & $5.47\text{--}5.50$ & $5.47\text{--}5.50$ & $-1.50\text{--}-1.67$ \\ 
\hline
\end{tabular}
\end{table}

Propagating the bound-state parameter uncertainties 
($f_1(0) = +0.0012 \pm 0.0035$ and $f_2(0) = -1.976 \pm 0.186$) 
together with the $9.5\%$ uncertainty in the $\Sigma^0$ 
mean lifetime $\tau_{\Sigma^0} = (7.4 \pm 0.7) \times 10^{-20}~\text{s}$, 
the predicted absolute branching ratio for the Dalitz decay 
$\Sigma^{0} \to \Lambda e^{+} e^{-}$ is
\be
\mathcal{B}(\Sigma^{0} \to \Lambda e^{+} e^{-}) 
=\left( 6.04^{+1.073}_{-1.0}\pm 0.57_{\tau_{\Sigma}}\right) \times 10^{-3}\,,
\ee
where the first uncertainty stems from the theoretical model 
parameters and the second reflects the experimental uncertainty 
in $\Gamma_{\text{total}}^{\text{exp}}(\Sigma^0)$. 
As shown in Table \ref{Table3}(a), in the theoretical error estimates, 
we have neglected the error contributed by $f_1$. 
This is primarily because the total error resulting from the error 
propagation of $f_1$ in both the active single-quark and diquark cases 
would cause the value of $f_1$ to cross the zero point, 
resulting in the branching ratio error having only an upper bound. 
Furthermore, since the decay width corresponding to $f_1(q^{2})$ 
is a function of $1 / q^5$, it is quite sensitive to the value of $f_1(0)$. 
However, when considering $f_{1}\not=0$, our calculated results 
are slightly higher than the predictions of other theories, 
but consistent with the BESIII experimental results, 
although they remain slightly lower than those results. 
When the exact electromagnetic gauge 
invariance ($f_1(0) = 0$) is enforced to remove this enhancement, 
the theoretical uncertainty reduces dramatically, yielding
\be
\mathcal{B}(\Sigma^0 \to \Lambda e^+ e^-)\big|_{f_1(0)=0} 
= \left( 5.47 \pm 0.25 \pm 0.52 \right) \times 10^{-3},
\ee
This result is in excellent agreement with the BESIII experimental value 
$\mathcal{B}_{\text{exp}}= (6.34 \pm 0.48) \times 10^{-3}$ 
but larger than the PDG data.
The ratio of the magnetic moment $\mu$ is expressed as:
\be
R_{\mu/\mu_{N}}=\frac{\mu}{\mu_{N}}=G_{M}(0)\frac{2m_{p}}{M_{\Sigma}+M_{\Lambda}}\,.
\ee
where $\mu_{N}$ represents the magnetic moment of the nucleon 
and $G_{M}(q^2)=f_{1}(q^2)+f_{2}(q^2)$. 
The obtained values of $R_{\mu/\mu_{N}}$ are summarized in Table~\ref{Table3}.
Our results are consistent with those of the BESIII experiment and the PDG.

Finally, we discuss the sensitivities of the input parameters to our results. 
In Table~\ref{parameter}, the central values of our results for the decay 
branching ratios correspond to the central ones of all 
$\beta$ in Table~\ref{parameter}, 
while those of upper (lower) uncertainties are calculated by taking 
the upper (lower) values of $\beta$ and $m_{[qq]}$, respectively. 
The upper (lower) limits of $\beta$ and $m_{[qq]}$ depend on the error 
in the form factors, and the error in the form factors is 
approximately $\pm$1$\sigma$ from the central value. 
Note that our results are based on fixed values of $m_q$ in Table~\ref{parameter}. 
We note that, different choices of these parameters will also affect the results.

\se{Conclusion}

Using the LFQM in the timelike region, 
we have calculated the form factor of the $\Sigma^{0} \to \Lambda$ 
electromagnetic transition matrix element and extended it to the 
entire decay physics region. 
Although the form factor in the timelike domain contains 
nonvalence contributions, the available phase space is small, 
resulting in a relatively small correction arising 
from the momentum transfer dependence of the transition form factor. 
In our calculations, we have also found that the contribution from 
weak neutral currents is virtually negligible; due to $G_{F}$, 
the branching ratio of the interference term is approximately $\sim10^{-10}$.
Finally, we have determined that the branching ratio and magnetic moment ratio 
for the $\Sigma^{0} \to \Lambda\,e^{+} e^{-}$ 
decay are $(6.04^{+1.073}_{-1.0}\pm 0.57_{\tau_{\Sigma}})\times 10^{-3}$ 
and $1.71\pm 0.16$, which are close to 
the BESIII experimental results and, even after accounting for the error margins, 
remain consistent with the PDG results. 
However, it can be seen from Table.~\ref{Table3} that the central value 
in case (a) exceeds the QED estimate quoted by the PDG. 
The value in case (b) is close to that estimate.

\section*{Acknowledgments}

This work is supported in part by 
the National Natural Science Foundation of China (NSFC) under Grant No. 12547104.

\section*{APPENDIX I : Operator Contraction and Fock-State Derivation}

We expand the initial and final baryon states in Fock space as follows:
\be
|B_i(P, S_z)\rangle &=& \int \{d^{3}p_{1}\}\{d^{3}p_{2}\}\, 
2(2\pi)^3 \delta^3(P - p_1 - p_2) \sum_{\lambda_1, \lambda_2} 
\Psi_i^{S,S_{z}}(p_1, p_2, \lambda_1, \lambda_2)  \,\nn \\ 
~~~~~&& b^\dagger_{q_1}(p_1, \lambda_1)\, a^\dagger_{D_i}(p_2, \lambda_2) |0\rangle, \nn \\
\langle B_f(P', S'_z)| &=& \int \{d^{3}p_{1}\}
\{d^{3}p_{2}\}\, 2(2\pi)^3 
\delta^3(P' - p'_1 - p'2) \sum_{\lambda'_1, \lambda'_2} \Psi_{f}^{*S,S_{z}}
(p'_1, p'_2, \lambda'_1, \lambda'_2) \,\nn \\ 
~~~~~&& \langle 0| a_{D_f}(p'_2, \lambda'_2)\, b_{q_1}(p'_1, \lambda'_1),
\ee
where $b^\dagger_{q_1}$ ($a^\dagger{D}$) creates the spectator quark 
(active diquark). For the active-diquark mechanism, $J^\mu{\text{em}}(0)$ 
acts solely on the diquark Hilbert space, so the vacuum expectation 
value factorizes into two independent contractions:
\be
&& \langle 0| a_{D_f}(p'_2, \lambda'_2)\, b_{q_1}(p'1, \lambda'_1)\, 
J^{\mu}_{\text{em}}(0)\, b^\dagger_{q_1}(p_1, \lambda_1)\, 
a^\dagger_{D_i}(p_2, \lambda_2) |0\rangle \nn \\
&& = \underbrace{\langle 0| b_{q_1}(p'_1, \lambda'_1) 
b^\dagger_{q_1}(p_1, \lambda_1) |0\rangle}_{2(2\pi)^3 p_1^+ \delta^3(p'_1 - p_1) 
\delta{\lambda'_1 \lambda_1}} \times \langle D_f(p'_2, \lambda'_2) 
| J^{\mu}_{\text{em}}(0) | D_i(p_2, \lambda_2) \rangle.
\ee

Consequently, the spectator quark spinors contract directly between the 
initial and final wave functions without any intervening $\gamma^\mu$ matrix:
\be
&& \sum_{\lambda_1} \Big[ \bar{u}(P', S'_z) \bar{\Gamma}f(\lambda'_2) 
u(p_1, \lambda_1) \Big] \Big[ \bar{u}(p_1, \lambda_1) \Gamma_i(\lambda_2) 
u(P, S_z) \Big]  \nn \\
&& = \bar{u}(P', S'_z)\, \bar{\Gamma}f(\lambda'_2)\, (\slashed{p}_1 + m_{q_1})\, 
\Gamma_i(\lambda_2) \, u(P, S_z),
\ee
while the active diquark polarization vectors contract directly 
with the effective diquark electromagnetic vertex via the on-shell 
spin-1 completeness relation:
\be
\sum_{\lambda} \epsilon_\beta(p_2, \lambda)\epsilon^{*}_{\nu}(p_2, \lambda) 
= -g_{\beta\nu} + \frac{p_{2\beta}p_{2\nu}}{m_{D_A}^2} \equiv \Pi_{\beta\nu}(p_2).
\ee
Conversely, in the complementary active single-quark mechanism, the 
electromagnetic current $\bar{q}_1\gamma^\mu q_1$ couples directly to 
the single quark spinors while the spectator diquark polarization 
states contract via $\delta_{\lambda'_2 \lambda_2}$.

\section*{APPENDIX II : $\text{SU}(3)$ Breaking and Normalized Flavor-Spin Combinations}

Under $\text{SU}(3)$ flavor symmetry breaking ($m_u = m_d \neq m_s$), 
the physical $\Sigma^0$ and $\Lambda$ states are mixtures of the pure 
isospin $I=1$ ($\Sigma^0_8$) and $I=0$ ($\Lambda_8$) octet states with the 
mixing angle $\theta_{\Sigma\Lambda}$:~\cite{mixing1,mixing2,mixing3}
\be
|\Sigma^0_{\text{phys}}\rangle &=& \cos\theta_{\Sigma\Lambda} |
\Sigma^0_8\rangle + \sin\theta_{\Sigma\Lambda} |\Lambda_8\rangle, \nn \\
|\Lambda_{\text{phys}}\rangle &=& -\sin\theta_{\Sigma\Lambda} |
\Sigma^0_8\rangle + \cos\theta_{\Sigma\Lambda} |\Lambda_8\rangle.
\ee
Isolating a single quark $q_1 \in {(s, u, d)}$ as the spectator with 
equal spectator probability ($1/3$ per quark flavor), 
the properly normalized 
($\langle \Sigma^0_8 | \Sigma^0_8 \rangle = \langle \Lambda_8 | \Lambda_8 \rangle = 1$) 
and orthogonal ($\langle \Lambda_8 | \Sigma^0_8 \rangle = 0$) 
flavor-spin decompositions of the pure octet states are
\be
|\Sigma^0_8\rangle &=& \frac{1}{\sqrt{3}} s[ud]_A 
+ \frac{1}{2}\left( u[ds]_S + d[us]_S \right) 
- \frac{1}{2\sqrt{3}}\left( u[ds]_A + d[us]_A \right), \nn \\
|\Lambda_8\rangle &=& \frac{1}{\sqrt{3}} s[ud]_S 
+ \frac{1}{2\sqrt{3}}\left( u[ds]_S - d[us]_S \right) 
+ \frac{1}{2}\left( u[ds]_A - d[us]_A \right).
\ee

Because $J^\mu_{\text{em}}$ preserves quark flavor, the spectator quark 
$q_1$ remains unchanged. Expanding 
$|\Sigma^0_{\text{phys}}\rangle \to |\Lambda_{\text{phys}}\rangle$ 
yields the 12 active-diquark flavor-spin transition channels with normalized 
weights $C^{(q_1)}_{i \to j}(\theta_{\Sigma\Lambda})$ listed in Table~\ref{tab:weights_norm}.
\begin{table}[h]
\caption{Normalized flavor-mixing weight coefficients $C^{(D)}_{q_1}(\theta_{\Sigma\Lambda})$  
with a spectator diquark $q_1$ and an active single quark.}
\centering
\renewcommand{\arraystretch}{1.35}
\begin{tabular}{ccccc}
\hline
\textbf{Spectator diquark($D$)} 
&\textbf{Active quark($q_1$)} 
&\textbf{$q_1$-Charge} 
&\textbf{Analytic Expression $C^{(D)}_{q_1}(\theta_{\Sigma\Lambda})$} \\
\hline
$[ud]_S$ & $s$ & $-1/3$ & 
$+\frac{1}{3}\sin\theta_{\Sigma\Lambda}\cos\theta_{\Sigma\Lambda}$  \\
$[ud]_A$ & $s$ & $-1/3$ & 
$-\frac{1}{3}\sin\theta_{\Sigma\Lambda}\cos\theta_{\Sigma\Lambda}$  \\
\hline
$[ds]_S$ & $u$ & $+2/3$ & 
$+\frac{1}{4\sqrt{3}}(\cos^2\theta_{\Sigma\Lambda}-\sin^2\theta_{\Sigma\Lambda})
- \frac{1}{6}\sin\theta_{\Sigma\Lambda}\cos\theta_{\Sigma\Lambda}$  \\
$[ds]_A$ & $u$ & $+2/3$ & 
$-\frac{1}{4\sqrt{3}}(\cos^2\theta_{\Sigma\Lambda}-\sin^2\theta_{\Sigma\Lambda})
+ \frac{1}{6}\sin\theta_{\Sigma\Lambda}\cos\theta_{\Sigma\Lambda}$  \\
\hline
$[us]_S$ & $d$ & $-1/3$ & 
$-\frac{1}{4\sqrt{3}}(\cos^2\theta_{\Sigma\Lambda}-\sin^2\theta_{\Sigma\Lambda})
- \frac{1}{6}\sin\theta_{\Sigma\Lambda}\cos\theta_{\Sigma\Lambda}$  \\
$[us]_A$ & $d$ & $-1/3$ & 
$+\frac{1}{4\sqrt{3}}(\cos^2\theta_{\Sigma\Lambda}-\sin^2\theta_{\Sigma\Lambda})
+ \frac{1}{6}\sin\theta_{\Sigma\Lambda}\cos\theta_{\Sigma\Lambda}$  \\
\hline
\end{tabular}
\label{tab:weights_quark_01deg}
\end{table}

\begin{table}[h]
\caption{Normalized flavor-mixing weights $C^{(q_1)}_{i \to j}(\theta_{\Sigma\Lambda})$ 
for $\Sigma^{0}_{\text{phys}} \to \Lambda_{\text{phys}}$ with a single 
spectator quark $q_1$ and an active diquark.}
\centering
\renewcommand{\arraystretch}{1.35}
\begin{tabular}{ccccc}
\hline
\textbf{Spectator($q_1$)}&\textbf{Active diquark($D$)} 
&\textbf{Channel}($i \to j$) 
&\textbf{Flavor-Mixing Weight $C^{(q_1)}_{i \to j}(\theta_{\Sigma\Lambda})$} \\
\hline
$s$ & $[ud]$ & $A \to S$ & $+\frac{1}{3}\cos^2\theta_{\Sigma\Lambda}$ \\
$s$ & $[ud]$ & $S \to A$ & $-\frac{1}{3}\sin^2\theta_{\Sigma\Lambda}$ \\
$s$ & $[ud]$ & $S \to S$ & 
$+\frac{1}{3}\sin\theta_{\Sigma\Lambda}\cos\theta_{\Sigma\Lambda}$ \\
$s$ & $[ud]$ & $A \to A$ & 
$-\frac{1}{3}\sin\theta_{\Sigma\Lambda}\cos\theta_{\Sigma\Lambda}$ \\
\hline
$u$ & $[ds]$ & $S \to S$ & 
$+\frac{1}{4\sqrt{3}}(\cos^2\theta_{\Sigma\Lambda} - \sin^2\theta_{\Sigma\Lambda}) 
- \frac{1}{6}\sin\theta_{\Sigma\Lambda}\cos\theta_{\Sigma\Lambda}$ \\
$u$ & $[ds]$ & $A \to A$ & 
$-\frac{1}{4\sqrt{3}}(\cos^2\theta_{\Sigma\Lambda} - \sin^2\theta_{\Sigma\Lambda}) 
+ \frac{1}{6}\sin\theta_{\Sigma\Lambda}\cos\theta_{\Sigma\Lambda}$ \\
$u$ & $[ds]$ & $A \to S$ & 
$-\frac{1}{12}\cos^2\theta_{\Sigma\Lambda} - \frac{1}{4}\sin^2\theta_{\Sigma\Lambda} 
+ \frac{1}{2\sqrt{3}}\sin\theta_{\Sigma\Lambda}\cos\theta_{\Sigma\Lambda}$ \\
$u$ & $[ds]$ & $S \to A$ & 
$+\frac{1}{4}\cos^2\theta_{\Sigma\Lambda} + \frac{1}{12}\sin^2\theta_{\Sigma\Lambda} 
+ \frac{1}{2\sqrt{3}}\sin\theta_{\Sigma\Lambda}\cos\theta_{\Sigma\Lambda}$ \\
\hline
$d$ & $[us]$ & $S \to S$ & $-\frac{1}{4\sqrt{3}}(\cos^2\theta_{\Sigma\Lambda} 
- \sin^2\theta_{\Sigma\Lambda}) 
- \frac{1}{6}\sin\theta_{\Sigma\Lambda}\cos\theta_{\Sigma\Lambda}$ \\
$d$ & $[us]$ & $A \to A$ & $+\frac{1}{4\sqrt{3}}(\cos^2\theta_{\Sigma\Lambda} 
- \sin^2\theta_{\Sigma\Lambda}) 
+ \frac{1}{6}\sin\theta_{\Sigma\Lambda}\cos\theta_{\Sigma\Lambda}$ \\
$d$ & $[us]$ & $A \to S$ & 
$+\frac{1}{12}\cos^2\theta_{\Sigma\Lambda} + \frac{1}{4}\sin^2\theta_{\Sigma\Lambda} 
+ \frac{1}{2\sqrt{3}}\sin\theta_{\Sigma\Lambda}\cos\theta_{\Sigma\Lambda}$ \\
$d$ & $[us]$ & $S \to A$ & 
$-\frac{1}{4}\cos^2\theta_{\Sigma\Lambda} - \frac{1}{12}\sin^2\theta_{\Sigma\Lambda} 
+ \frac{1}{2\sqrt{3}}\sin\theta_{\Sigma\Lambda}\cos\theta_{\Sigma\Lambda}$ \\
\hline
\end{tabular}
\label{tab:weights_norm}
\end{table}


\begin{thebibliography}{99}


\bi{BESIII}
M. Ablikim et al. [BESIII Collaboration], Measurement of Branching Fraction 
and Transition Magnetic Moment of the Hyperon
Dalitz Decay $\Sigma^{0}\to\Lambda\,e^{+}e^{-}$, 
arXiv:2608.16076v1 [hep-ex].

\bi{PDG}
S. Navas et al. (Particle Data Group), Phys. Rev. D 110, 030001 (2024).

\bi{Feinberg}
G. Feinberg, Internal Pair Creation in $\Sigma^{0}$ Decay, Phys. Rev. 109, 1019 (1958).

\bi{Abers}
Ernest S. Abers and Madjid Sharif, 
Parity violation in the decay $\Sigma^{0}\to\Lambda+e^{+}+e^{-}$,
Phys. Rev. D 16, 2237 (1977).

\bi{ChiralPT}
Bastian Kubis, Ulf-G. Mei$\rm{\beta}$ner, Baryon form factors in 
chiral perturbation theory, Eur. Phys. J. C 18: 747-756 (2001).

\bi{Granados}
Carlos Granados, Stefan Leupold, and Elisabetta Perotti, 
The electromagnetic Sigma-to-Lambda hyperon transition form
factors at low energies, Eur. Phys. J. A 53, 117 (2017).

\bi{Husek}
Tom\'{a}\v{s} Husek, Stefan Leupold, Radiative corrections for the decay 
$\Sigma^{0}\to\Lambda\,e^{+}e^{-}$, Eur. Phys. J. C 80, 218 (2020).

\bi{lf1}
H.-M. Choi and C.-R. Ji, Mixing angles and electromagnetic 
properties of ground state pseudoscalar and vector meson 
nonets in the light-cone quark model, Phys. Rev. D 59, 074015 (1999).

\bi{lf2}
H.-M. Choi and C.-R. Ji, Light-front quark model analysis
of exclusive $0^{-}\to 0^{-}$ semileptonic heavy meson decays, 
Phys. Lett. B 460, 461 (1999); 
Kaon electroweak form factors in the light-front quark model, 
Phys. Rev. D 59, 034001 (1998).

\bi{BS1}
S. J. Brodsky and D. S. Hwang, Exact light-cone wavefunction 
representation of matrix elements of electroweak currents, 
Nucl. Phys. B 543, 239 (1999).

\bi{BS2}
C. R. Ji and H. M. Choi, New progress in time-like exclusive processes, 
arXiv:hep-ph/0105248v3; Invited talk presented at the 
``2001 $e^{+}e^{-}$ Physics at intermediate energies workshop'', 
Stanford, CA, April 30-May 2, 2001, eConf C010430:T23.

\bi{BS3}
H.-M. Choi, C.-R. Ji, and L. S. Kisslinger, Skewed quark distribution
of the pion in the light-front quark model, Phys. Rev. D
64, 093006 (2001).

\bi{lf3}
Chong-Chung Lih and Chao-Qiang Geng, Semileptonic decays of $\Lambda^{+}_{c}$ 
in lightfront quark model with nonvalence contributions, Phys. Rev. D 112, 076023 (2025).

\bi{diquark1}
Mauro Anselmino, Enrico Predazzi, Svante Ekelin, Sverker Fredriksson and D. B. Lichtenberg, 
Diquarks, Rev. Mod. Phys. {\bf 65}, 1199 (1993).

\bi{diquark3}
P. Maris, Effective masses of diquarks, Few Body Syst. 32 (2002) 41-52.

\bi{diquark4}
Kai Watanabe, Quark-diquark potential and diquark mass from lattice QCD, 
Phys. Rev. D 105, 074510 (2022).

\bi{diquark2}
H. G. Dosch, M. Jamin and B. Stech, Diquarks, QCD sum rules, and weak decays, 
Z. Phys. C {\bf 42}, 167 (1989).

\bibitem{LihGeng}
Chong-Chung Lih and Chao-Qiang Geng, 
Time-like electromagnetic form factors of
$\Lambda$, $\Sigma$, and $\Xi^+$ in a light-front quark model, 
Phys. Rev. C {\bf 113}, 055501 (2026).

\bi{WF2}
Hong-Wei Ke, Xue-Qian Li, Zheng-Tao Wei, 
Diquarks and $\Lambda_{b}\to \Lambda_{c}$ weak decays, 
Phys. Rev. D 77, 014020 (2008). 

\bi{Melosh:1974cu}
H. J. Melosh, Quarks: Currents and constituents, Phys. Rev. {\bf D 9}, 1095 (1974).

\bi{LFcal1}
Salam Tawfiq, Patrick J. O'Donnell and J. G. K\"{o}rner, 
Charmed Baryon Strong Coupling Constants in a Light-Front Quark Model, 
Phys. Rev. {\bf D 58}, 054010 (1998).

\bi{LFcal2}
Hans-Christian Pauli, A compendium of light-cone quantization, 
Nucl. Phys. B - Proc. Suppl. {\bf 90} (2000) 259-272.

\bi{LFcal3}
G. P. Lepage and S. J. Brodsky, Exclusive processes in perturbative quantum chromodynamics, 
Phys. Rev. {\bf D 22}, 2157 (1980).

\bi{LFcal4}
Felix Schlumpf, Relativistic Constituent Quark Model of Electroweak Properties of Baryons, 
Phys. Rev. D 47 (1993) 4114; Phys. Rev. {\bf D 49} (1994) 6246 (erratum).

\bi{Actdquark1}
J.G. K\"{o}rner, P. Kroll, Heavy quark symmetry at large recoil: the case of baryons, 
Z. Phys. C 57, 383-390 (1993).

\bi{Actdquark2}
B. D. Keister, Rotational covariance and light-front current matrix elements, 
Phys. Rev. {\bf D 49}, 1500 (1994).

\bi{Actdquark3}
J. P. B. C. de Melo and T. Frederico, Covariant and light-front approaches 
to the $\rho$-meson electromagnetic form factors, 
Phys. Rev. {\bf C 55}, 2043 (1997).

\bi{Actdquark4}
Ho-Meoyng Choi and Chueng-Ryong Ji, Electromagnetic structure of 
the $\rho$ meson in the light-front quark model, 
Phys. Rev. {\bf D 70}, 053015 (2004).

\bi{Actdquark5}
P. Kroll, M. Schiirmann, and W. Schweiger, 
Electromagnetic form factors of the nucleon in the few GeV region, 
Z. Phys. A - Hadrons and Nuclei 338, 339 (1991).

\bi{Actdquark6}
G. Ramalho and K. Tsushima, Covariant spectator quark model 
description of the $\gamma^{*}\Lambda\to\Sigma^{0}$ transition, 
Phys. Rev. {\bf D 86}, 114030 (2012).

\bi{LFQM1}
Z. X. Zhao, Weak decays of heavy baryons in the light-front
approach, Chin. Phys. C 42, 093101 (2018); 
Z.-T. Wei, H.-W. Ke, and X.-Q. Li, Evaluating decay rates and asymmetries of 
$\Lambda_{b}$ into light baryons in the light-front quark model, 
Phys. Rev. D 80, 094016 (2009).

\bi{mixing1}
Dery, A., Ghosh, M., Grossman, Y. et al., 
SU(3)$_F$ analysis for beauty baryon decays. J. High Energ. Phys. 2020, 165 (2020).

\bi{mixing2}
R. Horsley et al. [QCDSF-UKQCD Collaboration], 
Lattice determination of Sigma-Lambda mixing, Phys. Rev. D 91, 074512 (2015).

\bi{mixing3}
N. Isgur, Isospin-violating mass differences and mixing angles: The role of quark masses,
Phys. Rev. D 21, 779(1980).



\end{thebibliography}
\end{document}